\documentclass[journal,10pt]{IEEEtran}
\usepackage[T1]{fontenc}
\usepackage{microtype,flushend,placeins}
\usepackage{amsmath,amssymb,booktabs,graphicx,array}
\usepackage[hidelinks]{hyperref}
\usepackage{tikz}

\newcommand{\diag}{\operatorname{diag}}
\newcommand{\col}{\operatorname{col}}
\newcommand{\re}{\operatorname{Re}}
\newcommand{\im}{\operatorname{Im}}

\begin{document}
\newcommand{\papertitle}{Optimal Operation Strategy II: Restoring Microgrid Stability Margins at Minimum Cost}
\title{\papertitle}
\hypersetup{pdftitle={\papertitle}}
\author{Qianxi~Tang\thanks{Qianxi Tang is with the School of Electrical and Electronic Engineering, Huazhong University of Science and Technology, Wuhan, China.}}
\maketitle

\begin{abstract}
If requested active and reactive power setpoints leave too little transient stability margin, should a microgrid operator redispatch power, retune converter controls, or combine the two? Once several corrections meet the requirement, how much would the operator pay to make the smallest change from the requested operating point instead of selecting the least-cost feasible schedule? We propose an optimal operation strategy that jointly selects power setpoints and converter control settings to minimize the one-hour operating cost subject to the required stability margin. We compare it with redispatch alone, retuning alone, and the smallest feasible adjustment to the request. Recovery analysis screens each offer against a bus fault and a distributed load increase. Its pre-disturbance equilibrium and damping bid determine its one-hour cost. In a four-inverter study with 1,254 offers, the lower-damping microgrid fails to recover electrically at the requested dispatch after a 400-ms fault. With a required margin of 100~ms above a 300-ms clearing time, redispatch alone costs EUR~89.60 and retuning alone costs EUR~79.58. The proposed strategy costs EUR~76.68 because a small damping increase permits more production at the cheapest inverter. Retuning alone also gives the smallest normalized adjustment and preserves both requested power setpoints. Allowing the active setpoint to move by 0.05~MW saves EUR~2.90 in the operating hour. Both corrections pass every electrical recovery test on the 50-ms duration grid through 500~ms. A separate solver for the same microgrid model verifies the return of active power, reactive power, voltage and frequency after the 400-ms fault and the load increase.

\end{abstract}

\section{Correcting an infeasible dispatch in a four-inverter microgrid}
The operator receives a requested active and reactive injection and the converter setting under which it will be delivered. A fault study predicts that the schedule cannot meet the specified transient stability margin. The first paper in this series addresses Question~1, predicting recovery for a specified schedule. This second paper addresses the two decisions that follow when that schedule falls short.

\emph{Question 2. Which action restores the margin at lowest cost?} Redispatch changes the requested injections while retaining the installed control settings. Retuning keeps the requested injections and changes a converter setting. Our proposed optimal operation strategy (strategy $B$) selects power and damping together. It can pay for additional damping when that allows a cheaper inverter to displace balancing generation and the energy savings exceed the damping charge.

\emph{Question 3. What is the cost of keeping the correction as small as possible?} A nearby schedule may be preferable for an operator committed to delivering the requested inverter injections. Another schedule farther from the request may meet the same stability requirement at lower cost. We compute both optima, report their changes in power and damping, and measure the difference in their one-hour bills.

Yuan \emph{et al.} incorporate stability constraints into distributed microgrid dispatch~\cite{yuan}. Fisher and Hiskens locate disturbance-recovery boundaries using inverse trajectory sensitivity~\cite{fisher}. Pan \emph{et al.} include converter frequency support in economic dispatch~\cite{pan}. We use the recovery test to identify acceptable corrections to a particular failed request. The equilibrium sets the generation and load-service costs of each correction. The converter bid prices its control change. These two calculations allow the three actions and the two operating objectives to be compared on common terms.

\subsection{Scheduled injections and network dynamics}
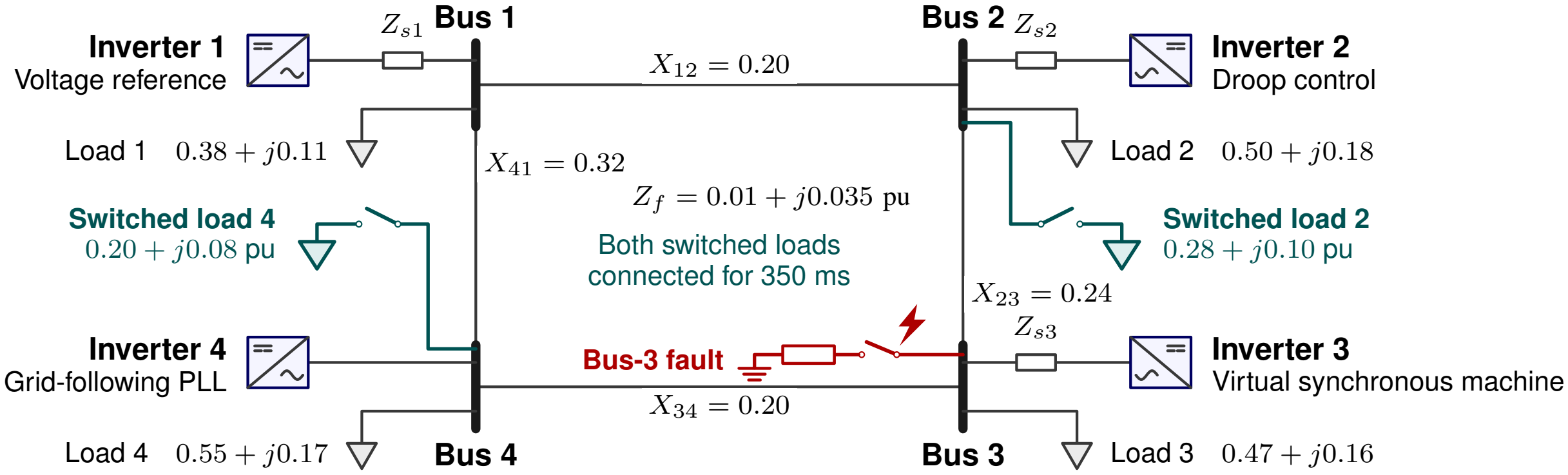
\begin{figure*}[!t]\centering
\begin{tikzpicture}[
    x=1cm,y=1cm,line cap=round,line join=round,
    wire/.style={draw=black!78,line width=.8pt},
    busbar/.style={draw=black!90,line width=2.7pt},
    device/.style={draw=blue!38!black,fill=blue!4,line width=.8pt},
    name/.style={font=\small\bfseries\sffamily},
    detail/.style={font=\footnotesize\sffamily},
    lineparam/.style={font=\footnotesize,fill=white,inner sep=2pt}]
% Bus order and branch reactances match case_model in validate_dispatch.m.
\draw[wire] (-2.50,1.55)--node[lineparam,above]{$X_{12}=0.20$}(2.50,1.55);
\draw[wire] (2.50,1.15)--node[lineparam,right,pos=.76]{$X_{23}=0.24$}(2.50,-1.15);
\draw[wire] (2.50,-1.55)--node[lineparam,below]{$X_{34}=0.20$}(-2.50,-1.55);
\draw[wire] (-2.50,-1.15)--node[lineparam,right,pos=.82]{$X_{41}=0.32$}(-2.50,1.15);
\foreach \bus/\side/\row/\ctrl/\lp/\lq in
  {1/-1/1/Voltage reference/0.38/0.11,2/1/1/Droop control/0.50/0.18,
   3/1/-1/Virtual synchronous machine/0.47/0.16,4/-1/-1/Grid-following PLL/0.55/0.17}{
  \begin{scope}[shift={(\side*2.50,\row*1.55)}]
    \draw[busbar] (0,-.43)--(0,.43);
    \ifnum\row=1
      \node[name,above] at (0,.46) {Bus \bus};
    \else
      \node[name,below] at (0,-.46) {Bus \bus};
    \fi
    \ifnum\side=1 \def\outanchor{west}\else \def\outanchor{east}\fi
    % Each converter and each local load has its own connection to the busbar.
    \draw[wire] (0,.25)--(\side*1.72,.25);
    \ifnum\bus<4
      \draw[wire,fill=white] (\side*.55,.17) rectangle (\side*.95,.33);
      \node[detail,above] at (\side*.75,.37) {$Z_{s\bus}$};
    \fi
    \begin{scope}[shift={(\side*2.03,.25)},xscale={-1*(\side)}]
      \draw[device] (-.31,-.26) rectangle (.31,.26);
      \draw[wire] (-.31,-.26)--(.31,.26);
      \draw[wire] (-.24,.17)--(-.07,.17) (-.24,.12)--(-.17,.12) (-.14,.12)--(-.07,.12);
      \draw[wire] (.035,-.13) sin (.09,-.085) cos (.145,-.13)
                                sin (.20,-.175) cos (.255,-.13);
    \end{scope}
    \node[name,anchor=\outanchor] at (\side*2.43,.39) {Inverter \bus};
    \node[detail,anchor=\outanchor] at (\side*2.43,.03) {\ctrl};
    \draw[wire] (0,-.25)--(\side*1.17,-.25)--(\side*1.17,-.58);
    \draw[wire,fill=black!8] (\side*1.17-.15,-.58)--(\side*1.17+.15,-.58)
                            --(\side*1.17,-.84)--cycle;
    \node[detail,anchor=\outanchor] at (\side*1.39,-.70)
        {Load \bus\quad $\lp+j\lq$};
  \end{scope}
}
% Fault and temporary-load switches are open in the pre-event network.
% Each temporary impedance connects in parallel with the permanent local load.
\foreach \side/\bus/\tap/\pd/\qd in
  {1/2/1.16/0.28/0.10,-1/4/-1.16/0.20/0.08}{
  \begin{scope}[xscale=\side]
    \draw[teal!65!black,line width=1pt]
       (2.50,\tap)--(2.99,\tap)--(2.99,.12)--(3.30,.12)
       (3.70,.12)--(4.13,.12)--(4.13,-.06);
    \draw[teal!65!black,line width=1.1pt] (3.30,.12)--(3.62,.28);
    \draw[teal!65!black,fill=white] (3.30,.12) circle (.029) (3.70,.12) circle (.029);
    \draw[teal!65!black,fill=teal!13,line width=1pt]
       (3.95,-.06)--(4.31,-.06)--(4.13,-.34)--cycle;
  \end{scope}
  \ifnum\side=1 \def\outanchor{west}\else \def\outanchor{east}\fi
  \node[detail,text=teal!65!black,anchor=\outanchor] at (\side*4.43,.18)
       {\bfseries Switched load \bus};
  \node[detail,text=teal!65!black,anchor=\outanchor] at (\side*4.43,-.16)
       {$\pd+j\qd$ pu};
}
\foreach \fy/\col/\pattern/\faultname in
   {-1.22/red!68!black/solid/Bus-3 fault}{
  \begin{scope}[shift={(0,\fy)}]
    \draw[\col,\pattern,line width=1pt] (2.50,0)--(1.82,0);
    \draw[\col,line width=1.1pt] (1.82,0)--(1.51,.13);
    \draw[\col,fill=white] (1.82,0) circle (.028) (1.46,0) circle (.028);
    \draw[\col,\pattern,line width=1pt] (1.43,0)--(1.18,0)
                     (.65,0)--(.36,0)--(.36,-.135);
    \draw[\col,fill=white,line width=.85pt] (.65,-.09) rectangle (1.18,.09);
    \draw[\col,line width=.85pt] (.20,-.14)--(.52,-.14)
                   (.25,-.20)--(.47,-.20) (.30,-.26)--(.42,-.26);
    \node[detail,text=\col,anchor=east] at (.17,-.05) {\bfseries\faultname};
  \end{scope}
}
\node[lineparam,fill=none] at (.53,.37) {$Z_f=0.01+j0.035$ pu};
\node[detail,text=teal!65!black,align=center] at (0,-.25)
     {Both switched loads\\connected for 350 ms};
\fill[red!68!black] (2.03,-.70)--(1.84,-.93)--(1.95,-.93)
                     --(1.85,-1.13)--(2.12,-.86)--(2.00,-.86)--cycle;
\end{tikzpicture}
\caption{Four-inverter microgrid. The red shunt applies the bus-3 fault. The two teal switches add loads at buses~2 and~4 simultaneously. Each schedule is tested against the fault and the load increase in separate simulations. Permanent loads are specified at rated voltage on a 1-MVA base.}\label{fig:ring}
\end{figure*}

Figure~\ref{fig:ring} shows the system used to price both decisions.

\begin{table}[t]\centering
\caption{Four-bus microgrid data on a common 1-MVA base. Load ratings refer to unit voltage.}
\label{tab:network}
\footnotesize\setlength{\tabcolsep}{4pt}\begin{tabular}{clcc}\toprule
Bus & Converter & Load $P^0+jQ^0$ & Source $R+jX$\\\midrule
1 & Isochronous voltage source & $.38+j.11$ & $.018+j.18$\\
2 & Active-power droop & $.50+j.18$ & $.022+j.22$\\
3 & Virtual synchronous machine & $.47+j.16$ & $.025+j.25$\\
4 & Grid-following current source & $.55+j.17$ & ---\\\bottomrule
\end{tabular}
\end{table}
The four converters occupy successive buses of a ring with series reactances $(.20,.24,.20,.32)$ pu on branches $(12,23,34,41)$, with resistance one tenth of reactance. Each bus supplies the admittance $\ell_i-jq_{L,i}$ given by its unit-voltage load in Table~\ref{tab:network}. Unit~1 fixes its internal phasor at $1.04\angle0$ and balances generation, losses and delivered load. Unit~2 schedules $.42+j.12$ pu and unit~4 schedules $.32+j.06$ pu. Set $p=P_3^\star$, $q=Q_3^\star$. At every $(p,q)$ solve the AC power flow, compute the internal phasors of units~2 and~3 from the terminal voltage plus their source impedance drop, and hold their magnitudes fixed over the event.

With $v_i$ the terminal phasor and $P_i=\re(v_i\overline{I_i})$, the relative angle and frequency laws are
\begin{align}
 \dot\delta_2&=16(.42-P_2), \qquad \dot\delta_3=\omega_3,\\
 .022\dot\omega_3&=p-P_3-D(k)\omega_3,\\
 \dot\delta_4&=24\im(v_4e^{-j\delta_4}),\quad D(k)=D_0+.21k.
\end{align}
Unit~4 injects $\overline{S_4^\star}e^{j\delta_4}/|v_{4,e}|$. The algebraic network solves Kirchhoff's current law at all buses for each integration stage. Since $\omega_{3,e}=0$, changing $k$ in this implementation has no direct effect on equilibrium power. During a fault the mismatch $p-P_3$ accelerates the virtual machine. Damping then changes both its clearing state and its subsequent trajectory.
The numerical model integrates these four outer-loop states and solves the phasor network algebraically. The network uses series impedances at the fundamental frequency. The controller representation omits inner-loop and electromagnetic states. Fault-mode virtual impedance changes the delivered current, and an explicit current screen determines whether an offer is admissible.

\subsection{Cost and distance definitions}
One pu equals 1~MW or 1~Mvar on the common base. Let $c=(90,55,30,45)$ EUR/MWh. With $\Delta h=1$~h, the cost per operating interval in EUR is
\begin{equation}
 C_\gamma=\Delta h\sum_{i=1}^4
 \left(c_iP_{i,e}+90\ell_i[1-|v_{i,e}|^2]_+\right)+\gamma k^2.
 \label{eq:actualcost}
\end{equation}
The second term inside the sum values foregone service to each voltage-dependent load at EUR~90/MWh. The final term is the bid for enabling a damping setting for the interval. The baseline bid coefficient is $\gamma=22$~EUR. This is a modeled service charge. Actual adjustment costs require bids, qualification and a specification of how often the charge applies. The nearest-point comparison uses $L=\diag(1/.45,1/.25,1)$ for $w=(p,q,k)$. A different normalization changes the meaning of a small adjustment.

\section{Selecting a correction that restores the required margin}
Write $w=(u,k)$, where $u$ contains the independent active and reactive injections and $k$ selects an allowed controller setting. For a given load and topology let $H(e,w)=0$ determine the pre-event equilibrium $e$. Denote the target post-event equilibrium by $e_c^+$. At the required margin, the set $\mathcal F$ contains decisions satisfying static voltage, power and current constraints, event-on current limits, and the prescribed recovery tests. In the continuous formulation its recovery condition for contingency $c$ is
\begin{equation}
 x_c(w,\tau)\in\mathcal R_c(w)
 \qquad 0\le\tau\le \tau_{\rm op,c}+m_{\rm req,c},
 \label{eq:F}
\end{equation}
where $x_c$ is the clearing state and $\mathcal R_c$ is the post-event recovery region of $e_c^+$. A scalar indicator convenient for a duration sweep is $m(w)=\tau_b(w)-\tau_{\rm op}$, where $\tau_b$ denotes the first loss of recovery along the specified duration direction. A point that recovers at $\tau_{\rm op}$ may still violate the required margin. The study evaluates \eqref{eq:F} on a 50-ms grid of fault durations. For the nominal-damping original-branch criterion, we additionally refine the first observed pass--fail interval at the selected schedules. For lower-damping electrical recovery, we report the tested durations and the same-model solver check at 400~ms.

\subsection{From clearing states to a set of cost values}
For a fixed schedule $w$, the fault-on flow starts at $e(w)$ and traces a curve $\tau\mapsto x_c(w,\tau)$ through state space. Its preimage of the post-fault recovery region is the set of admissible clearing times
\begin{equation}
 T_R(w)=\{\tau\ge0:x_c(w,\tau)\in\mathcal R_c(w)\}.
\end{equation}
The duration of the initial recovery interval defines the directional stability margin
\begin{equation}
 m_R(w)=\sup\{t:[0,t]\subseteq T_R(w)\}-\tau_{\rm op}.
 \label{eq:pullback}
\end{equation}
Using the initial interval protects against a loss of recovery at an intermediate duration even if recovery reappears at a longer duration. For a required margin $r$, set $t_r=\tau_{\rm op}+r$. Let $\mathcal G(r)$ impose static limits, the independent load test and the current ceiling for all required durations. The set of attainable costs is the image of the permitted schedules:
\begin{align}
 \mathcal W(r)&=\{w\in\mathcal G(r):[0,t_r]\subseteq T_R(w)\},\nonumber\\
 \mathcal C(r)&=\{C(e(w),w):w\in\mathcal W(r)\}.\label{eq:image}
\end{align}
In the present numerical study the second disturbance is a fixed load pulse, so its recovery and current checks enter $\mathcal G(r)$ at every margin. Two schedules can have the same stability margin while paying different energy and damping charges. Thus the recovery region determines which bids are admissible, and the equilibrium and the bids assign their monetary values. Restricting these offers to the controls available to the operator lets us compare the three corrective actions. In the numerical map, each schedule stores the last consecutively accepted duration on the sampled grid. A schedule passing the largest test has a right-censored grid margin. We make no inference about untested durations.

\subsection{Question 2. Proposed optimal operation with redispatch and retuning}
Fix the required margin $r$ and suppose the request $w_0=(u_0,k_0)$ fails the test. Write $\mathcal F=\mathcal W(r)$ and $C(w)=C(e(w),w)$. The three action classes share the fault, load, device and price assumptions:
\begin{align}
 \mathcal F_D&=\{(u,k)\in\mathcal F:k=k_0\},\nonumber\\
 \mathcal F_K&=\{(u,k)\in\mathcal F:u=u_0\},\qquad
 \mathcal F_B=\mathcal F.\label{eq:classes}
\end{align}
For each class $j$, choose its lowest-cost feasible offer and record the controls it changes. The proposed strategy searches the full offer set $\mathcal F_B$. Either the power commands or the damping setting can remain at the requested value if changing it would increase the bill. By set inclusion its minimum bill cannot exceed either restricted minimum. A strict saving over both restricted minima establishes that coordinating the controls has economic value. If strategy $B$ keeps $k=k_0$, the operator can implement the optimum by redispatch alone. Each bid includes the charges triggered by the selected action.

\subsection{Question 3. Compare minimum modification with minimum cost}
Now give both strategies access to every offer in $\mathcal F_B$. In the simulation $w=(p,q,k)$ consists of unit~3's active and reactive commands and its damping setting. Strategy $A$ minimizes the normalized change from the request. The proposed optimal operation strategy $B$ selects the least-cost feasible schedule:
\begin{equation}
 w_A\in\arg\min_{w\in\mathcal F_B}\|L(w-w_0)\|_2,\qquad
 w_B\in\arg\min_{w\in\mathcal F_B} C(w).
 \label{eq:AB}
\end{equation}
The norm weights changes to the two scheduled injections and the damping setting. We also report the changes in MW and Mvar so that an operator can judge the impact on the scheduled injection at unit~3. If both power commands must be preserved exactly, retuning within $\mathcal F_K$ gives the least-cost correction consistent with that commitment. More generally, contractual limits on allowed deviations can be imposed on both strategies before using \eqref{eq:AB}. Strategy $A$ attains the smallest adjustment under the chosen weights. Strategy $B$ attains the smallest bill. Their costs coincide precisely when the selected nearest schedule is also a cost minimizer.

\subsection{Marginal cost of moving the recovery boundary}
At a regular equilibrium,
\begin{equation}
 e_w=-H_e^{-1}H_w,\qquad
 \frac{d C}{d w}=C_w+C_e e_w.
 \label{eq:costgrad}
\end{equation}
For a regular boundary locally described by $b(w,\tau_b)=0$, the duration gradient is $a=\nabla_w\tau_b=-\nabla_w b/b_\tau$, using total derivatives that include clearing-state dependence. On the recovering side, inverse post-event trajectory sensitivity can locate a regular boundary \cite{fisher}. For a recovering trajectory $x^+(t;w,\tau)$, the implemented boundary check uses
\begin{equation}
 G_T(w,\tau)=\left[\max_{0\le t\le T}
 \|S\,\partial_\tau x^+(t;w,\tau)\|_2\right]^{-1},
 \label{eq:inverse}
\end{equation}
with $S=\diag(1,1,.1,1)$ for the four-state model. Extrapolating $G_T$ from the recovering side estimates the original-branch boundary. The electrical-band test is evaluated directly. For a perturbation along direction $d$ with $a^\top d\ne0$, the local cost per additional second of margin is
\begin{equation}
 \frac{dC}{dm_R}\bigg|_d=
 \frac{(C_w+C_e e_w)d}{a^\top d}.
\end{equation}
This directional price includes the change in the balancing unit's injection and the explicit price of the controller change. A controller adjustment can move this boundary even when it leaves the initial economic dispatch unchanged. Distinct branches, active current limits and a change in the limiting contingency may cause a kink. One-sided derivatives and time-domain simulation are appropriate there.

Let $h=m_{\rm req}-m(w_0)>0$. A minimum-change predictor with $W=L^\top L\succ0$ has the solution
\begin{equation}
 \Delta w_A=\frac{h\,W^{-1}a}{a^\top W^{-1}a}
 \label{eq:predict}
\end{equation}
for a single active linearized margin constraint, in the absence of other active bounds. It follows from stationarity of $\tfrac12\Delta w^\top W\Delta w$ subject to $a^\top\Delta w=h$. For an economic predictor, minimize $\nabla C^\top\Delta w+\tfrac12\Delta w^\top B\Delta w$ under the same constraint and device bounds, with a positive definite local curvature model $B$. The linear term prices an exchange of generation even when the requested setting carries no retuning charge. For an interior solution of the exact cost problem with a single active margin, $\nabla C=\lambda a$ for a nonnegative multiplier $\lambda$. Its units are cost per additional second of required margin. These derivative relations explain a local choice. Final costs and feasibility in this paper are recomputed for each discrete offer.

\subsection{Pricing the two comparisons over a range of requirements}
For action class $j\in\{D,K,B\}$ (redispatch, retuning, or proposed optimal operation), write $\mathcal F_j(r)$ for the acceptable offers when the required extra fault duration is $r$. Hold the load test, device limits and bids fixed. The value function and the cost of keeping the adjustment small are
\begin{align}
 V_j(r)&=\min_{w\in\mathcal F_j(r)}C(e(w),w),\label{eq:value}\\
 \Delta C_A(r)&=C(w_A(r))-V_B(r)\ge0 .
\end{align}
For the proposed strategy, $V_B(r)=\min\mathcal C(r)$ in \eqref{eq:image}. An empty offer set has value $+\infty$. Increasing $r$ adds clearing-time tests to every offer, so $\mathcal F_j(r_2)\subseteq\mathcal F_j(r_1)$ for $r_2>r_1$. It follows that each minimum cost is nondecreasing. Where a continuous optimum is regular, the active margin multiplier gives $dV_j/dr$. With discrete bids the measured increment $V_j(r_2)-V_j(r_1)$ prices the change between two specified requirements.

\subsection{Comparing the two objectives at equal achieved margin}
A normalized construction isolates the choice of objective from any variation in achieved margin. Let the admissible set be an ellipse with center $(.73,.62)$ and semiaxes $(.75,.64)$ in dispatch--retuning coordinates $(s,k)$. Define the physical recovery set in this illustration by adding a Euclidean disk of radius $.44$ to the ellipse. Every point on the ellipse boundary then has the same $.44$ distance to the recovery boundary. For a dimensionless example, take the cost
\begin{equation}
 \widetilde C=1.90+2\{1-\exp[-3.4(s^2+1.8k^2)]\}.
\end{equation}
From $(0,0)$ the first feasible points on the two axes cost 3.169 for dispatch and 3.392 for retuning. The full-set minimum costs 2.424. For a request of $(1.40,0)$ the Euclidean projection is $(1.259,.166)$, at distance .218 and cost 3.892. The economic optimum $(.218,.152)$ is 1.192 away. Figure~\ref{fig:compare3d}(a) shows the nearest point $A$ and the cost minimum $B$ on the same surface. Both lie on the admissible boundary, where $m(A)=m(B)=.44$. This construction enforces equal achieved margins. The microgrid comparisons below enforce a common required minimum and measure the margin attained by each schedule where a boundary can be located. The calculation follows by projecting onto the ellipse in the Euclidean metric for the first objective and the $\diag(1,1.8)$ metric about the origin for the second. This example has dimensionless costs and distances. The following experiment obtains the recovery constraint directly from converter trajectories and reports the cost in EUR.

\section{Simulation verification of the corrective decisions}
\subsection{Disturbances, offers, and acceptance tests}
The request is $(p,q,k)=(1.05,.25,0)$. A shunt of impedance $.01+j.035$ pu faults bus~3. The three voltage sources insert $j.24$ pu of virtual impedance during the fault. We take 300~ms as the operating clearing time and test required margins $r=0,50,100,150,200$~ms. For each $r$ we simulate fault durations from 50~ms through $300+r$~ms at 50-ms intervals. A separate 350-ms load increase adds $.28-j.10$ and $.20-j.08$ pu of admittance at buses~2 and~4. The pre-event network is restored after either disturbance. Thus each schedule has its own physically defined target equilibrium for both tests.

The offer grid contains $p=.65:.025:1.10$, $q=.05:.05:.30$, and $k=0:.1:1$. All 1,254 combinations are evaluated. Static limits are $|v_i|\in[.90,1.12]$, $|I_i|\le1.30$, $P_i\ge0$ and $|S_i|\le1.35$ pu. Each fault and load test also enforces a 3-pu event-on current ceiling. Two base damping settings use $D(k)=D_0+.21k$ with $D_0=.055$ or $.0275$. For a given schedule, both cases use the same pre-fault power flow, prices and fault impedance. Reducing $D_0$ changes how the machine dissipates the imbalance accumulated during the fault.

For \emph{electrical recovery}, let $y_i=(P_i,Q_i,|v_i|,f_i)$ and let $y_{i,e}$ denote its pre-event value at the same schedule. Frequency in each fixed network mode is $f_i=50+\im(\overline v_i\dot v_i)/(2\pi|v_i|^2)$ Hz. For the tolerance vector $b=(.02\ \mathrm{MW},.02\ \mathrm{Mvar},.02\ \mathrm{pu},.10\ \mathrm{Hz})$, define
\begin{equation}
 E_y(t)=\max_{i,j}\frac{|y_{ij}(t)-y_{ij,e}|}{b_j}.
\end{equation}
Recovery requires $E_y\le1$ at all sampled times from 15.75 to 16~s after removal. Settling time is measured from removal to the first sample after the final band violation. A second policy additionally requires return to the \emph{original angle branch}: each continuously tracked angle must be within .002~rad of its pre-event value and $|\omega_3|<.02$~rad/s over the final .25~s of an 8-s record. A $2\pi$ shift can leave the electrical operating point unchanged. The two policies therefore price different operating requirements.

The offer screen uses switching-aligned fourth-order Runge--Kutta with a 10-ms step. Selected actions at nominal damping are also screened at 5~ms. For both base settings, separate adaptive integrations (MATLAB \texttt{ode45}, relative tolerance $10^{-9}$, absolute tolerance $10^{-11}$) check the 400-ms fault and the load disturbance from each selected equilibrium. The duration-grid optima are exact for the enumerated offers and sampled tests. The gaps between tested durations and the finite observation windows limit what they establish about the continuous recovery set.

\subsection{Question 2. Which action restores electrical recovery at lowest cost?}
The principal comparison uses $D_0=.0275$ and a required margin of 100~ms. At the requested $(p,q,k)=(1.05,.25,0)$, the longest consecutively accepted fault duration on the 50-ms grid is 250~ms. The adaptive simulation of the 400-ms fault also fails the electrical recovery test. The largest terminal deviation during the final quarter-second is 138 times its band. The same request recovers from the load disturbance in 2.83~s. This is a case in which the fault changes the economic decision even when the operator requires only recovery of $P,Q,|v|,f$.

\begin{table}[!t]\centering
\caption{Actions at lower base damping for a 100-ms electrical stability margin. Settling times (s) are measured from fault clearance or load removal. A dash indicates electrical nonrecovery by 16~s. All offers shown have $q=.25$.}\label{tab:weak}
\footnotesize\setlength{\tabcolsep}{4pt}
\begin{tabular}{lrrrrrr}\toprule
Rule & $p$ & $k$ & Distance & EUR & Fault (s) & Load (s)\\\midrule
Request &1.050&.0&.000&79.36&---&2.83\\
Redispatch &.875&.0&.389&89.60&7.73&2.81\\
Retuning &1.050&.1&.100&79.58&4.24&1.72\\
\shortstack[l]{Proposed optimal\\operation ($B$)} &1.100&.1&.149&76.68&4.70&1.73\\
Nearest &1.050&.1&.100&79.58&4.24&1.72\\\bottomrule
\end{tabular}\end{table}

At the same required margin and under the same load and current tests, 43 redispatch offers, 10 retuning offers and 1,023 unrestricted offers qualify. Table~\ref{tab:weak} gives each class minimum. Redispatch alone reduces unit~3 output by .175~MW and transfers much of that load to the expensive balancing unit. Its one-hour bill is EUR~89.60. Retuning alone buys $k=.1$, which increases $D$ by .021 for EUR~.22 and preserves the requested power flow. The proposed strategy buys that same damping increment and increases unit~3 production by .05~MW. This displaces balancing generation and lowers the bill to EUR~76.68. Its one-hour bill of EUR~76.68 saves EUR~12.92 over redispatch alone and EUR~2.90 over retuning alone. All three class minima keep $q=.25$~Mvar, although the search allowed $q$ to vary. Redispatch alone remains a feasible alternative if controller changes have not been qualified.

\subsection{Question 3. What does the smallest feasible adjustment cost?}
\begin{figure}[!t]\centering
\includegraphics[width=.99\columnwidth]{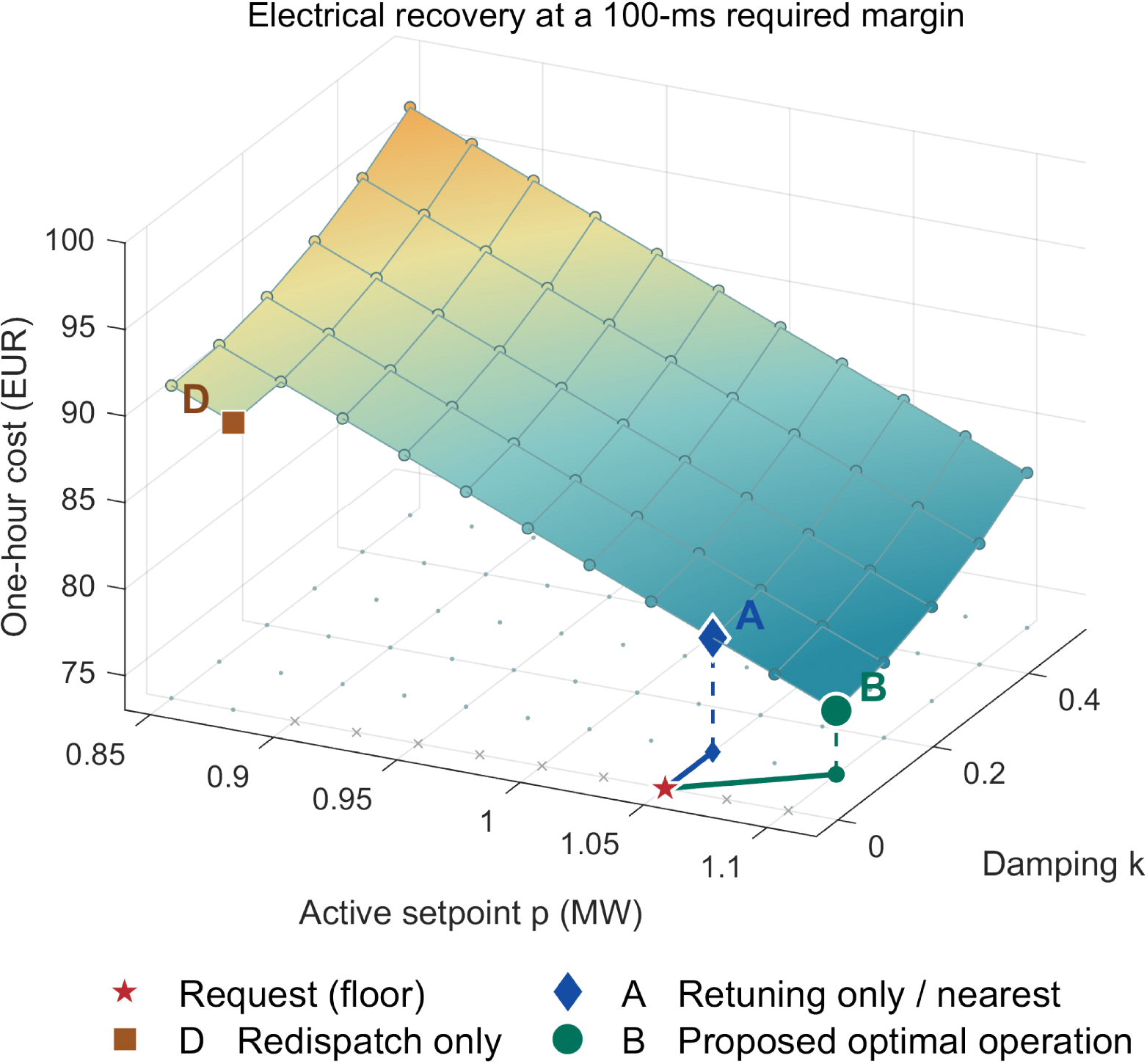}
\caption{Lower damping, 100-ms required electrical margin. At $q=.25$~Mvar, the plotted feasible offers include the minima found over the full grid. Redispatch alone ($D$) leaves the damping setting unchanged. Retuning alone ($A$) preserves the requested power commands and is the nearest feasible adjustment. Proposed optimal operation ($B$) buys the same damping setting as $A$ and raises active power by .05~MW. Its lower position gives the EUR~2.90 saving over $A$. Floor segments show changes from the request.}\label{fig:principal}\end{figure}

For the same failed request, strategy $A$ is the retuning-only offer in Table~\ref{tab:weak}. It preserves both power commands and changes $k$ by .1. Strategy $B$ buys the same damping change and increases $p$ by .05~MW. The normalized adjustment grows from .100 to .149, while the bill falls from EUR~79.58 to EUR~76.68. Preserving unit~3's requested active and reactive injections therefore costs EUR~2.90 more for this hour. The nearest correction settles 0.46~s sooner after the fault. Both meet the prescribed recovery bands. The economic objective rewards the cheaper power allocation and assigns no additional payment for earlier settling. Figure~\ref{fig:principal} locates the three class winners on the same cost surface and shows why retuning alone is also the nearest choice.

Table~\ref{tab:equilibria} gives the electrical targets used to assess these outcomes. Changing only damping preserves all four pre-fault targets. Changing the active-power command at bus~3 also changes the balancing unit's reactive injection and all bus voltages. Each simulation therefore compares the measured outputs against the targets for its selected schedule.

\begin{table}[!t]\centering
\caption{Pre-disturbance operating points of the request and the proposed optimal operation strategy at lower damping. All terminal frequencies are 50~Hz. Power is in MW/Mvar and voltage is in pu.}\label{tab:equilibria}
\footnotesize\begin{tabular}{crrrcrrr}\toprule
&\multicolumn{3}{c}{Request}& &\multicolumn{3}{c}{Proposed optimal operation}\\\cmidrule{2-4}\cmidrule{6-8}
Bus & $P$ & $Q$ & $|v|$ && $P$ & $Q$ & $|v|$\\\midrule
1 & .082 & .230 & .997 && .029 & .240 & .996\\
2 & .420 & .120 & .990 && .420 & .120 & .989\\
3 & 1.050 & .250 & .999 && 1.100 & .250 & .998\\
4 & .320 & .060 & .981 && .320 & .060 & .980\\\bottomrule
\end{tabular}\end{table}

The three lower-damping class winners pass every fault test through 500~ms. Their sampled margins are right-censored at +200~ms. The first loss of electrical recovery was not observed, so their achieved physical margins cannot be ranked from this sweep. At the five sampled margin requirements, 1,066, 1,035, 1,023, 1,023 and 1,023 offers, respectively, pass the electrical and device tests. The EUR~76.68 schedule selected by the proposed strategy survives every added test. Even though tighter requirements exclude some offers, they carry no additional cost while the cheapest schedule stays feasible. This result applies to the sampled 50--500-ms fault durations.

\subsection{Checking the selected schedules with a second time-domain solver}
\begin{figure*}[!t]\centering
\includegraphics[width=.91\textwidth]{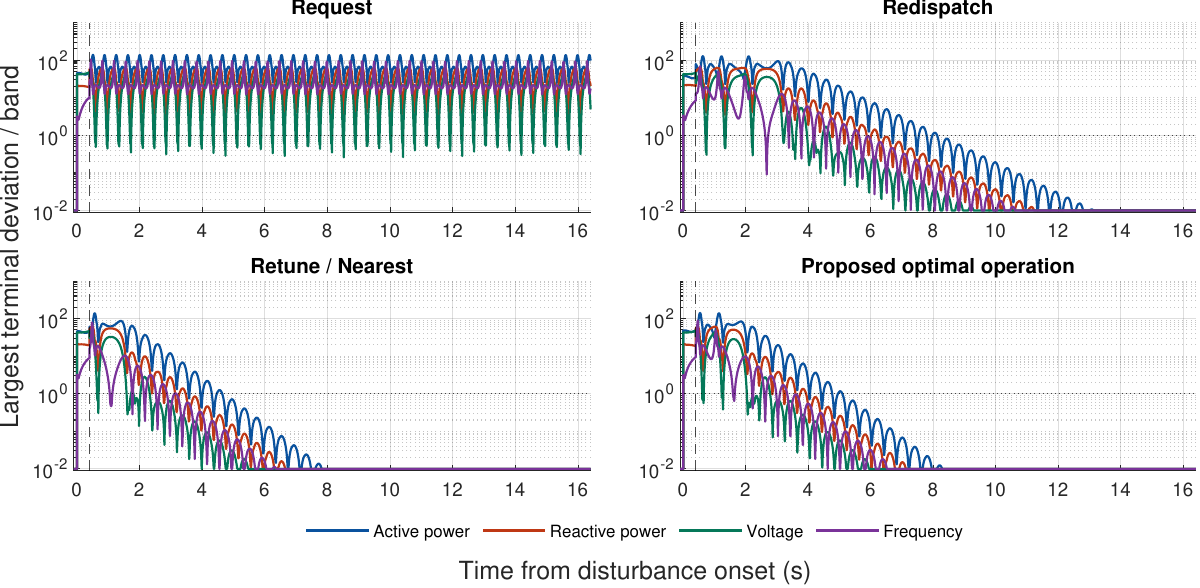}
\caption{Lower damping, 400-ms bus-3 fault. The fault is applied at $t=0$ and cleared at the vertical dashed line. For each of $P,Q,|v|,f$, the ordinate is the largest absolute deviation from the schedule's equilibrium across buses, divided by that quantity's band. The dotted line marks the band edge. Values below .01 are drawn at .01. Retuning and minimum change select the same offer.}\label{fig:weakfault}\end{figure*}

\begin{figure*}[!t]\centering
\includegraphics[width=.91\textwidth]{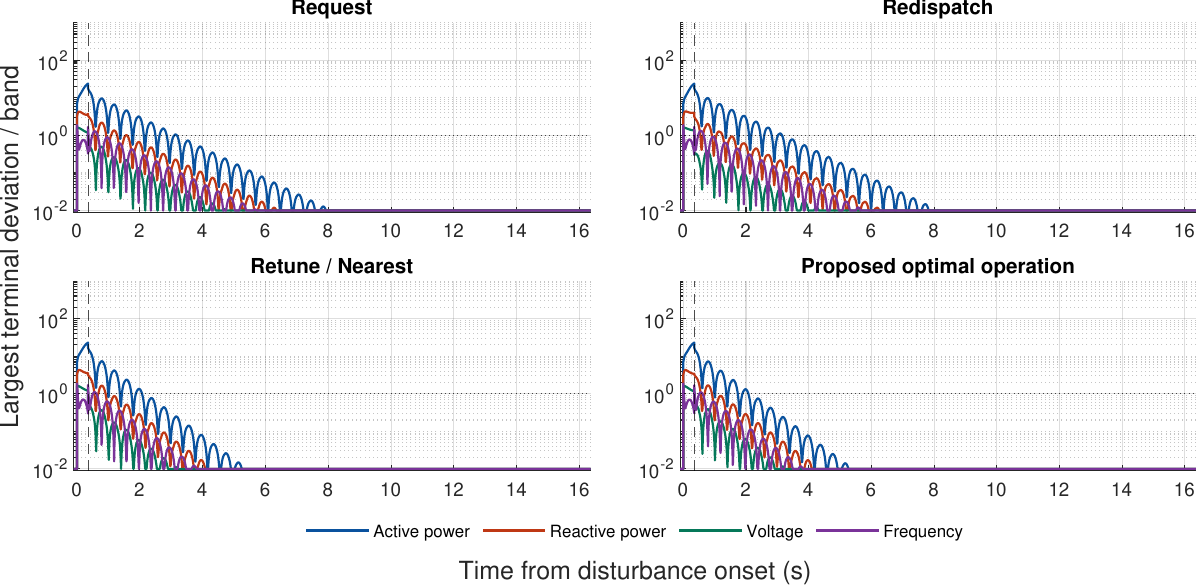}
\caption{Lower damping, 350-ms load increase at buses~2 and~4. The vertical dashed line marks load removal. Each panel uses the schedule and scales of Fig.~\ref{fig:weakfault}. The original request returns to its electrical operating point after this disturbance.}\label{fig:weakload}\end{figure*}

Figures~\ref{fig:weakfault} and~\ref{fig:weakload} show the lower-damping cases in Table~\ref{tab:weak}. Each curve reports the largest deviation among the four terminals for a single electrical quantity. Thus a value below one on all four curves places every terminal in its own operating band. For the 400-ms fault, the requested operating point continues to exhibit deviations through the end of the observation window. The schedule selected by strategy $B$ returns all sixteen outputs to their bands 4.70~s after clearance. During the separate load test, the same schedule settles 1.73~s after the loads are disconnected. After the 400-ms fault, the three distinct lower-damping corrections all meet the electrical bands and fail the original-branch test. They qualify here because the operator specified electrical recovery. At nominal damping, the request recovers electrically in 3.63~s after fault clearance despite failing the original-branch test. Strategy $B$ in Table~\ref{tab:act} meets both conditions, settling electrically in 1.83~s.

\begin{figure*}[!t]\centering
\includegraphics[width=.99\textwidth]{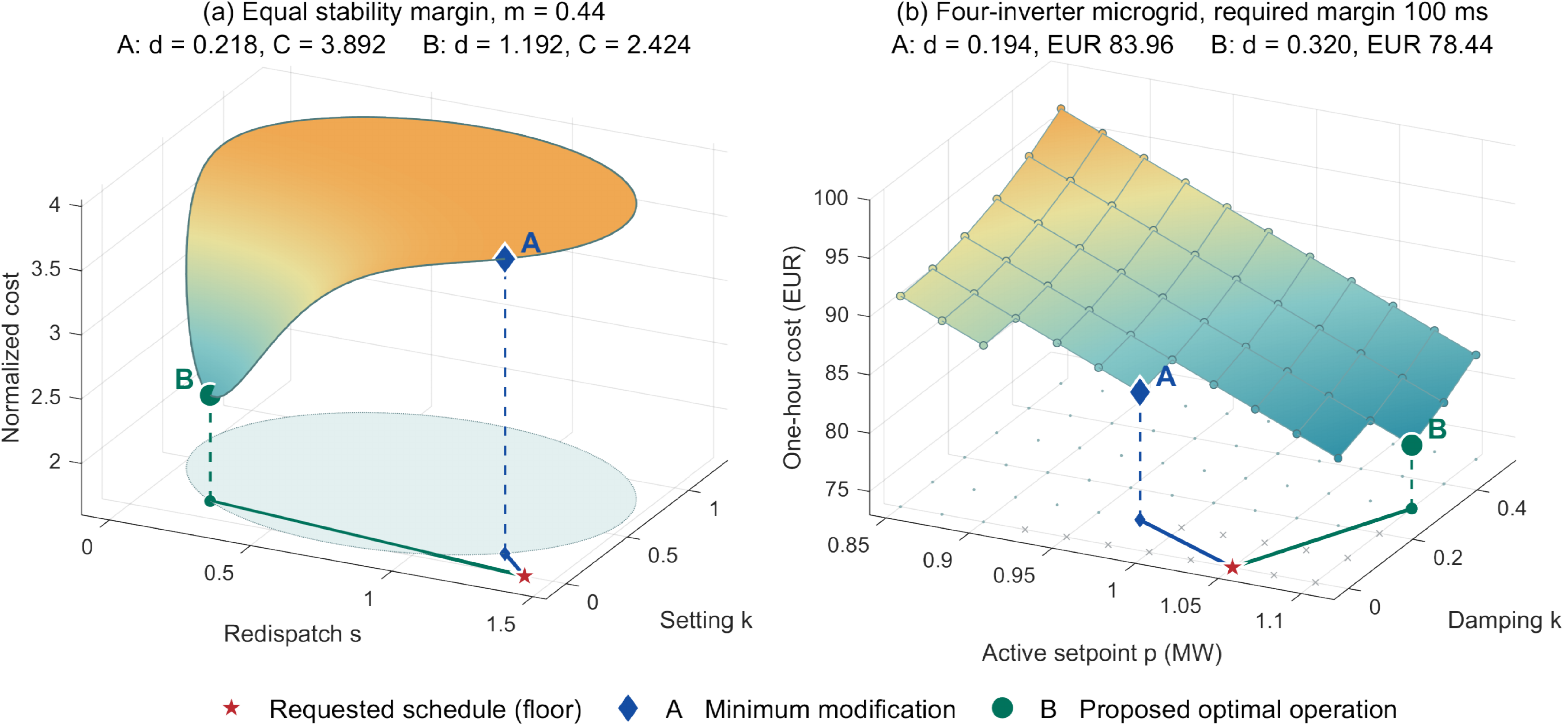}
\caption{Minimum modification ($A$, diamond) and proposed optimal operation ($B$, circle). Height gives cost. The star marks the requested schedule on the floor. Floor segments show the two changes, and dashed verticals connect their endpoints to their costs. (a) The normalized example of Section~II gives the same .44 margin at both points. (b) Nominal-damping microgrid with a required 100-ms margin above the 300-ms clearing time and return to the original branch and electrical operating point. The view shows the neighborhood of the request at $q=.25$~Mvar. Dots on the surface are tested feasible offers, mesh faces join adjacent offers for display, and gray floor crosses mark excluded offers. Both optima were selected over all 1,254 offers, including all six reactive setpoints.}\label{fig:compare3d}\end{figure*}

\subsection{Repeating the action comparison with an original-branch requirement}
For the original-branch test, a separate duration scan at a 5-ms integration step uses a 10-s record, 25-ms duration increments and ten bisections of the first pass--fail interval. The request first fails this check at about 336.0~ms. Thus the request tolerates the 300-ms event but offers only 36.0~ms of the required 100-ms extra margin. Of the 1,254 offers, 1,078 satisfy static limits and 1,017 pass the entire sampled event screen. Table~\ref{tab:act} reports the selected actions. The one-hour cost includes generation, foregone load service and the setting bid. The first row is the cost of the request, which fails the branch requirement, and serves only as a reference.

\begin{table}[t]\centering\caption{Nominal damping with a 100-ms required margin above 300~ms. $\tau_b$ estimates the first clearing duration that loses the original branch.}\label{tab:act}
\footnotesize\setlength{\tabcolsep}{4pt}\begin{tabular}{lrrrrrr}\toprule
Rule &$p$ &$q$ &$k$ & Dist. & $\tau_b$ (ms) & EUR\\\midrule
Request    &1.050&.25&.0&.000&336.0&79.36\\
Redispatch &.900&.25&.0&.333&403.6&88.13\\
Retune     &1.050&.25&.2&.200&416.2&80.24\\
\shortstack[l]{Proposed optimal\\operation ($B$)} &1.100&.25&.3&.320&433.5&78.44\\
Nearest    &.975&.25&.1&.194&410.6&83.96\\\bottomrule
\end{tabular}\end{table}

Redispatch alone shifts the responsibility for 0.15~MW away from the unit with the lowest energy offer. Retuning alone preserves the request at an additional EUR~0.88. Under the proposed strategy, an increase in damping permits unit~3 to supply a further 0.05~MW. Unit~1 then supplies 0.0287~MW, compared with 0.0815~MW in the request. The new dispatch saves EUR~2.90 before the EUR~1.98 setting charge. The net saving relative to the request is EUR~0.92. Strategy $B$ has a further 33.5~ms of branch headroom above the required 400~ms on the refined duration scan. The four selected actions meet the same 100-ms lower bound.

\begin{figure}[!t]\centering\includegraphics[width=.95\columnwidth]{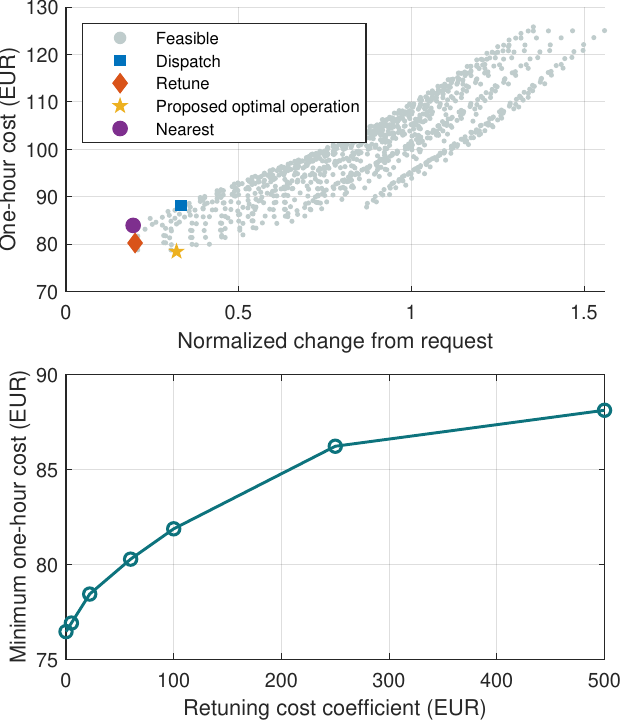}
\caption{Feasible offer costs against their distance from the request at $\gamma=22$ EUR (top). Repricing every feasible decision at each indicated coefficient gives the minimum-cost envelope (bottom). Lines between sampled coefficients guide the eye.}\label{fig:act}\end{figure}

\subsection{Minimum modification and minimum cost at nominal damping}

Both the nearest and the economic problems in \eqref{eq:AB} have access to every feasible offer in Fig.~\ref{fig:act}. The nearest decision changes $p$ by $-.075$ pu and $k$ by $.1$. The cost minimum changes $p$ by $+.05$ pu and $k$ by $.3$. Their distances are .194 and .320, respectively. In Fig.~\ref{fig:compare3d}(b), $A$ lies closer to the request under the metric $L$, while $B$ lies lower on the cost surface. Taking the extra .126 of normalized adjustment saves EUR~5.52 over the operating hour. The refined original-branch duration scan gives achieved margins of 110.6~ms at $A$ and 133.5~ms at $B$. Both meet the same 100-ms requirement. If unit~3 must deliver both requested power commands, retuning alone does so for EUR~80.24, a premium of EUR~1.80 over the proposed strategy. The nearest schedule costs EUR~83.96 and changes active power because its objective also penalizes the damping adjustment.

Local derivatives explain the reversal in active power. Centered perturbations $(.0025,.0025,.01)$ around $(1.05,.25,.1)$ give $\nabla\tau_b\simeq(-.459,.190,.399)$ seconds per unit of $(p,q,k)$ and $\nabla C\simeq(-58.10,1.52,4.40)$ EUR per unit. As a cross-check, for each perturbed schedule we extrapolated inverse peak trajectory sensitivity to zero from two recovering fault durations 10 and 5~ms below the bracket midpoint. The peak uses the Euclidean norm of the angle sensitivities and the frequency sensitivity divided by ten, over the first 10~s after clearance. Central differences of these boundary estimates give $(-.458,.188,.401)$ for the same three derivatives. Using the direct derivatives in the directional price formula, an additional 10~ms of original-branch margin locally costs about EUR~1.27 through a reduction in $p$ alone, or EUR~0.11 through an increase in $k$ alone. These are first-order estimates at the stated schedule. Discrete bids are priced using their recomputed equilibria. Raising $p$ therefore saves money but consumes time margin, while raising $k$ purchases margin. Along a locally constant-margin direction with $dq=0$, one needs $dk/dp\simeq1.15$. The net marginal cost is then approximately $-58.10+1.15(4.40)=-53.0$ EUR per pu of $p$. The time-domain simulation confirms that the proposed strategy can exploit this direction using the available offers.

\subsection{How the recovery test and operating bids select the winners}
\begin{figure*}[!t]\centering
\includegraphics[width=.99\textwidth]{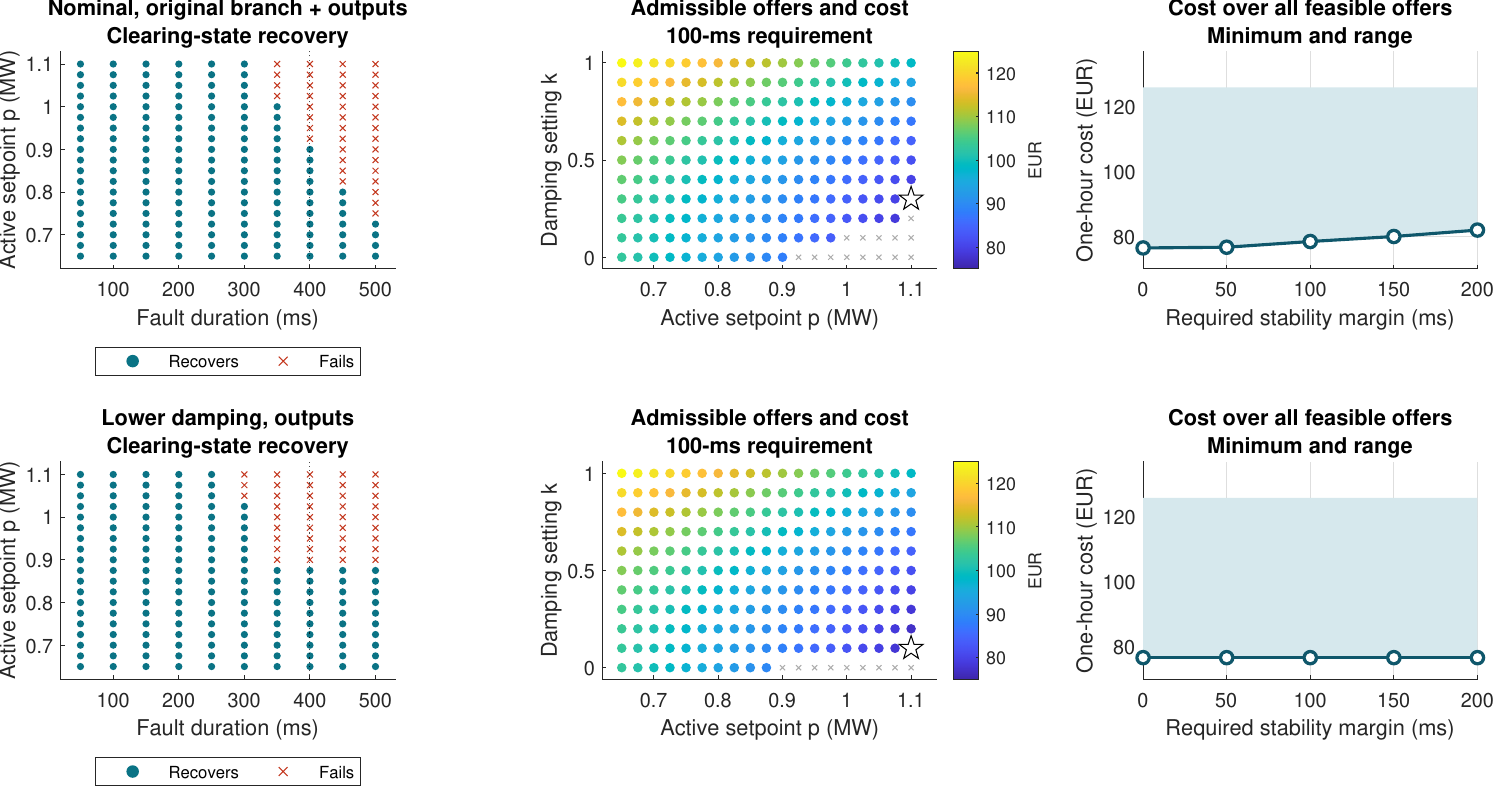}
\caption{Mapping recovery to cost. Top: nominal damping with terminal-output and original-branch recovery. Bottom: lower damping with terminal-output recovery. Left: raw fault tests at $q=.25$, $k=0$; the vertical line marks 400~ms. Middle: the $q=.25$ slice of the admissible set at $r=100$~ms. Gray crosses fail at least one requirement. Color denotes one-hour cost, and the star locates the global minimum, which lies on this slice in both cases. Right: shading spans the lowest and highest feasible costs over the entire offer grid; circles give $V_B(r)$. Intermediate costs need not be available.}\label{fig:map}\end{figure*}

Figure~\ref{fig:map} constructs \eqref{eq:image} from individual simulations. The left column fixes the reactive command and damping bid and changes active power and clearing time. Each mark is a simulated clearing state classified by the recovery test. At a required 100-ms margin the 400-ms test and all earlier tests must pass. The middle column retains that requirement and allows the damping bid to vary. Each colored offer passes the fault, load and device tests, and its color gives the one-hour cost at its own equilibrium. The final column includes every reactive command and evaluates the full cost set at five requirements. The operator reads the minimum expenditure that satisfies each requirement from the lower edge, and can then recover the corresponding dispatch and damping offer.

\begin{table}[t]\centering
\caption{From a margin requirement to a one-hour cost. $N$ counts acceptable schedules, $V_B$ is the minimum one-hour cost in EUR under the proposed strategy, and $k^*$ is the purchased damping setting. All tabulated minimizers use $p=1.10$, $q=.25$.}\label{tab:value}
\footnotesize\setlength{\tabcolsep}{4pt}
\begin{tabular}{rrrrcrrr}\toprule
&\multicolumn{3}{c}{Nominal, branch and outputs}&&\multicolumn{3}{c}{Lower, outputs}\\
\cmidrule{2-4}\cmidrule{6-8}
$r$ (ms)& $N$ & $V_B$ & $k^*$ && $N$ & $V_B$ & $k^*$\\\midrule
0   & 1078 & 76.46 & .0 && 1066 & 76.68 & .1\\
50  & 1063 & 76.68 & .1 && 1035 & 76.68 & .1\\
100 & 1017 & 78.44 & .3 && 1023 & 76.68 & .1\\
150 & 954  & 79.98 & .4 && 1023 & 76.68 & .1\\
200 & 880  & 81.96 & .5 && 1023 & 76.68 & .1\\\bottomrule
\end{tabular}\end{table}
Table~\ref{tab:value} illustrates two outcomes of shrinking the recovery-feasible set. At a 100-ms requirement the nominal offer set for the proposed strategy contains 1,017 cost values counted with multiplicity, ranging from EUR~78.44 to EUR~125.84. The lower-damping electrical set contains 1,023 offers, ranging from EUR~76.68 to EUR~125.84. Selecting the least expensive point in each set yields the two marked schedules in Fig.~\ref{fig:map}. At nominal damping, increasing the margin from 50 to 100~ms excludes the lowest-cost offer and raises the bill by EUR~1.76. At lower damping under the electrical criterion, the same increase removes twelve offers and leaves the minimum unchanged.

\subsection{Nominal damping and the cost of additional margin}
\begin{figure*}[!t]\centering
\includegraphics[width=.90\textwidth]{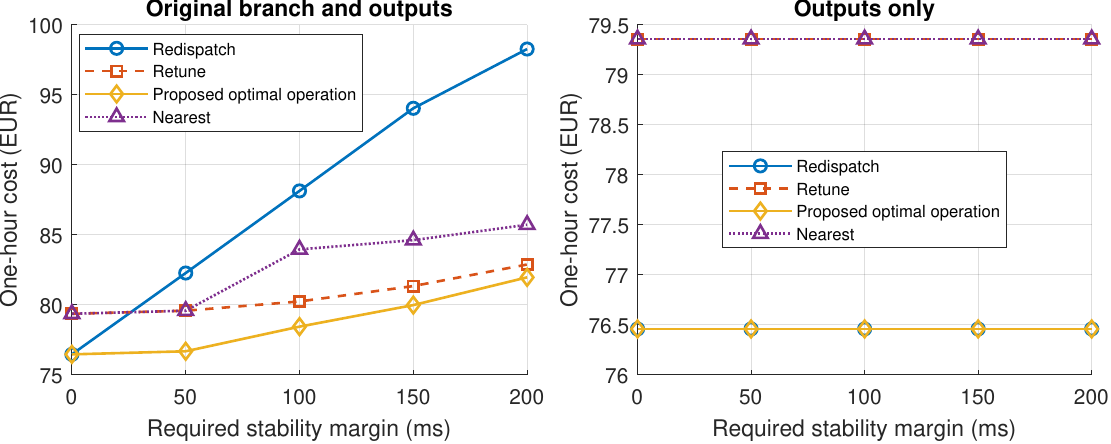}
\caption{Cost versus required stability margin at nominal damping. Each point is an optimization over all offers that pass the load test and every sampled fault duration up to the requirement. The left panel also requires return to the original angle branch. Overlapping curves in the right panel indicate identical costs for the proposed strategy and redispatch alone, and for retuning and minimum change. Lines connect tested requirements.}\label{fig:value}\end{figure*}

Figure~\ref{fig:value} prices each increase in the duration requirement at nominal damping. With electrical recovery as the sole recovery criterion, all 1,078 statically acceptable offers pass both disturbances at every tested margin. The inexpensive unit can supply $p=1.10$ at $q=.25$, $k=0$ for EUR~76.46 throughout. The requested schedule also passes. A prediction that the request loses its original branch at 336~ms would therefore give the wrong economic instruction if used as evidence of electrical nonrecovery.

With the additional original-branch condition, the minimum one-hour costs at $r=0,50,100,150,200$~ms are EUR~76.46, 76.68, 78.44, 79.98 and 81.96. The active and reactive setpoints stay at $(1.10,.25)$ as the optimal damping offer increases from $k=0$ to $.1,.3,.4,.5$. An EUR~80 budget buys 150~ms on this grid. A further 50~ms costs EUR~1.98. At 100~ms the operator pays EUR~1.98 above the electrical-only minimum to require return to the original branch.

\subsection{Extending current protection through recovery}
Clearing a fault removes the virtual impedance and can produce a peak current larger than the fault-on peak. To assess its impact, we imposed the same 3~pu limit through the full 8-s recovery window for every fault duration and load pulse. This leaves 806 feasible offers. Redispatch alone costs EUR~99.98 at $(.70,.25,0)$, retuning alone costs EUR~87.28 at $(1.05,.25,.6)$, and the proposed strategy costs EUR~87.24 at $(1.10,.25,.7)$. Their worst sampled post-clear currents are 2.987, 2.954 and 2.948~pu, respectively. The nearest correction is $(.95,.25,.4)$ at EUR~88.73. The saving from the proposed strategy over retuning alone shrinks from EUR~1.80 to about EUR~0.04. At that difference, the precision of the bids and protection model matters to the operating decision.

\subsection{When control becomes too expensive}
Returning to the event-on current limit in Table~\ref{tab:act}, repricing the same trajectories isolates the effect of the controller bid. At $\gamma=60$~EUR the optimum becomes $(1.10,.30,.20)$ at EUR~80.28. At $\gamma=250$~EUR the minimum is $(.975,.25,.10)$ at EUR~86.24. This is also the nearest correction, so the two objectives now select the same offer and the cost premium is zero. At $\gamma=500$~EUR the operator selects redispatch alone at EUR~88.13. Pure bid changes allow the operator to reprice the same feasible schedules. Changes to loads or network topology require a new recovery test.

\section{Conclusion}
For the failed request in the lower-damping microgrid, the proposed optimal operation strategy buys a small damping increase and raises the least expensive inverter's active-power setpoint by .05~MW. Over one hour it costs EUR~76.68, retuning alone costs EUR~79.58, and redispatch alone costs EUR~89.60. Both the fault and load simulations recover at the selected settings. The ranking depends on the bids and the protection policy. In the nominal-damping case with the original-branch requirement, increasing the damping bid coefficient to EUR~500 makes redispatch alone the least-cost action.

The nearest feasible correction preserves unit~3's requested injections in the lower-damping case. Its normalized adjustment is .100, compared with .149 for the proposed strategy, and it costs EUR~2.90 more. At nominal damping the corresponding premium is EUR~5.52 at the baseline bid and falls to zero when both rules select the same offer at the EUR~250 coefficient. At the nominal baseline bid, keeping unit~3's two power commands fixed costs only EUR~1.80 above the minimum. The difference arises because the minimum-modification rule also penalizes movement in damping. An operator free to change both power and damping can select the feasible offer with the smallest bill. These comparisons apply to the modeled offers, the reduced four-inverter network and the specified disturbance tests.


\begin{thebibliography}{9}
\bibitem{yuan} W. Yuan \emph{et al.}, “Transient stability constrained distributed optimal dispatch for microgrids: A state-based potential game approach,” \emph{IET Renewable Power Generation}, vol. 17, pp. 1609--1621, 2023. \href{https://doi.org/10.1049/rpg2.12698}{doi:10.1049/rpg2.12698}.
\bibitem{fisher} M. W. Fisher and I. A. Hiskens, “Determining disturbance recovery conditions by inverse sensitivity minimization,” \emph{IEEE Trans. Power Syst.}, vol. 41, no. 2, pp. 1406--1415, 2026. \href{https://doi.org/10.1109/TPWRS.2025.3600275}{doi:10.1109/TPWRS.2025.3600275}.
\bibitem{pan} Z. Pan, T. Wu, K. Xie, and T. Zhao, “Co-optimization of nodal frequency stability and converter-based frequency support in low-inertia power system economic dispatch via region-partitioned convex learning,” \emph{Int. J. Electr. Power Energy Syst.}, vol. 182, art. 112237, 2026. \href{https://doi.org/10.1016/j.ijepes.2026.112237}{doi:10.1016/j.ijepes.2026.112237}.
\end{thebibliography}
\end{document}